\documentclass[11pt]{article}

\usepackage{fontspec}

\usepackage{amsmath,amssymb,graphicx,booktabs,tabularx,geometry,xurl,hyperref}

\begin{document}

\title{Generative AI and Customer Service Performance: Field Evidence from Automation and Augmentation at Scale}

\author{Pedro C. Pimentel, Fernando S. de Paiva, and Herlani A. B. Junior\\Sem Parar Corpay, São Paulo, Brazil}

\date{}

\maketitle

\section*{Abstract}

Generative Artificial Intelligence (GenAI) is increasingly entering customer service through two organizational configurations: automation of customer-facing interactions and augmentation of frontline employees. This paper examines both configurations in production operations at a Brazilian mobility and payments platform. Study 1 analyzes daily chatbot-containment rates before and after the introduction of GenAI in a customer-facing chatbot. Mean daily containment was higher during the GenAI period across all comparison windows, although interrupted time-series estimates varied by window. Study 2 draws on an initial panel covering 5,611 operator-month observations for 1,219 operators. Using operator and provider-by-month fixed effects, the analysis found that recorded copilot use was associated with lower rates of repeat calls for the same reason, while associations with average handling time and customer satisfaction were not statistically significant. By examining automation and augmentation within a common service system, this research highlights the importance of assessing GenAI through multiple operational outcomes.

\section{Introduction}

Generative Artificial Intelligence (GenAI) is increasingly part of the operational infrastructure of customer service in most businesses, which have been deploying the technology in at least two distinct configurations. One is automation, in which AI interacts directly with customers through self-service channels, and the other is augmentation, in which AI supports employees who remain responsible for the service encounter. Both configurations promise scalable access to corporate knowledge and more consistent problem resolution, while redistributing tasks, decision rights, and accountability in different ways (Raisch \& Krakowski, 2021; Ferraro et al., 2024).

Despite the emerging evidence regarding the impacts of GenAI in customer-service operations (Brynjolfsson et al., 2025; Ni et al., 2026), questions remain about how GenAI relates to performance across different configurations of customer service. Customer-facing automation and employee-facing augmentation involve different tasks and may be evaluated using different operational outcomes. Examining both configurations within the same broader service system offers an opportunity to investigate how GenAI deployment and use relate to performance across distinct service workflows.

Research on AI business value suggests that adopting a technically capable system does not automatically produce organizational outcomes. Rather, value depends on how AI is combined with complementary resources and integrated into organizational processes (Enholm et al., 2022). Consistent with this perspective, Westenberger et al. (2022) identify organizational and technological factors that can contribute to AI project failure, while Challapally et al. (2025) underscore challenges in integrating GenAI into everyday workflows and translating pilots into measurable business outcomes. These considerations direct attention to choices such as knowledge integration, workflow redesign, employee adoption, escalation rules, and the allocation of tasks between people and technology.

Within this context, the automation–augmentation paradox emphasizes that automating tasks and supporting human work are interdependent organizational choices rather than mutually exclusive technology strategies (Raisch \& Krakowski, 2021). From this perspective, understanding GenAI in customer service requires attention not only to the model itself, but also to the configuration through which it is embedded in service work.

These service configurations also have implications for performance measurement. Research on contact-center management emphasizes the importance of assessing both operational efficiency and service effectiveness rather than relying on a single indicator (Tate \& van der Valk, 2008). Empirical research has also examined how operational indicators relate to customer satisfaction, treating these as distinct but potentially related dimensions of performance (Oliveira \& Joia, 2011).

Against this background, we ask: How are GenAI deployment and use associated with customer-service performance when the technology is embedded in automation and augmentation workflows? We investigate this question at a Brazilian mobility and payments platform that deployed GenAI in two complementary layers of customer service. In the self-service layer, a GenAI-enabled chatbot was introduced to address a broader set of customer requests without human assistance. In the assisted-service layer, an AI copilot provided frontline operators with contextual information and workflow support while operators retained responsibility for customer interactions. Figure 1 illustrates these configurations within the broader service system.

\begin{center}\includegraphics[width=0.95\linewidth]{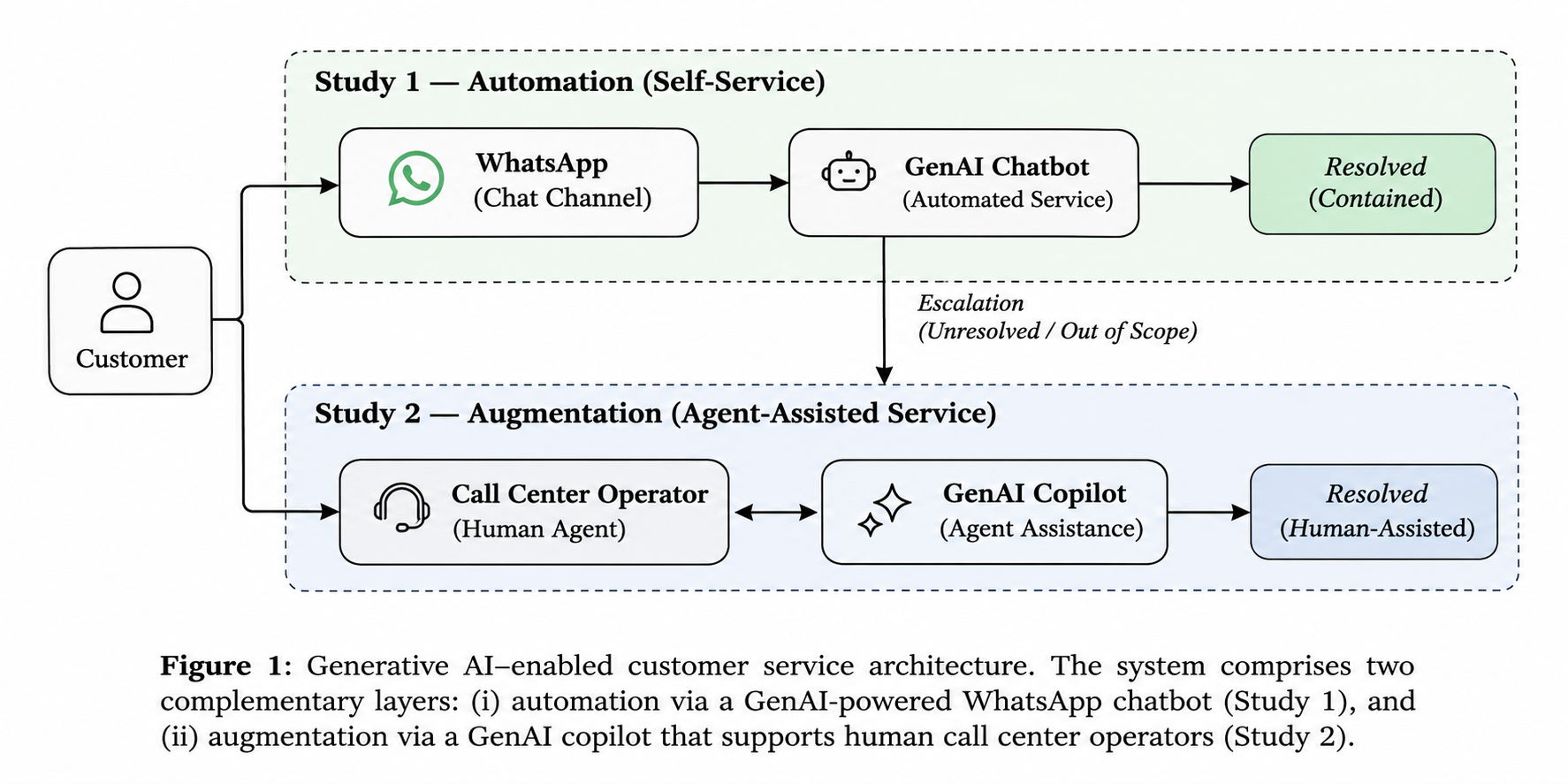}\end{center}

\noindent\textbf{Figure 1. Generative AI–Enabled Customer Service Architecture}

Note. Study 1 examines containment in a GenAI-enabled WhatsApp chatbot. Study 2 examines operational outcomes associated with frontline operators’ use of an AI copilot. The figure represents the two configurations within the broader service system.

We address the research question through two quantitative field studies and examine four types of service performance indicators: chatbot containment, customer recontact, average handling time, and customer satisfaction. Study 1 examines daily chatbot-containment rates before and after the introduction of GenAI in the customer-facing chatbot. Study 2 analyzes an operator-month panel covering two external service providers and examines whether logged copilot use is associated with recontact rates, average handling time, and customer satisfaction. The studies provide complementary analyses of two service configurations rather than a direct comparison of their relative effectiveness.

These indicators capture different aspects of service performance, from the use of self-service and subsequent customer contact to interaction duration and customers’ evaluations of service. Together, they provide a broader assessment than any single measure, while recognizing that neither containment nor the absence of recontact independently establishes that a customer’s issue was resolved.

We found that mean daily chatbot containment was higher after the introduction of GenAI and that recorded copilot use was associated with lower customer recontact across all three intervals examined (i.e., 24 hours, 7 days, and 30 days) while the associations with average handling time and customer satisfaction were not statistically significant. Together, these findings suggest that GenAI deployment and use may be associated with different dimensions of service performance, although the observational designs do not establish causal effects.

The paper makes three contributions. First, it adds field evidence from production deployments to research on GenAI and customer-service performance. Second, it brings customer-facing automation and employee-facing augmentation into a common organizational setting, illustrating how distinct configurations can be examined as complementary layers of a service system. Third, it advances a resolution-oriented assessment of service performance by considering containment and recontact alongside measures of interaction speed and customer satisfaction. This approach highlights the importance of interpreting multiple indicators together while recognizing that each capture only part of the service outcome.

\section{Theoretical Background and Hypotheses Development}

\subsection{Artificial intelligence and business value}

Organizations increasingly use Artificial Intelligence (AI) to support decisions, automate activities, and improve interactions with customers. However, adopting an AI system does not automatically generate business value given that its operational consequences depend on how technological capabilities are combined with organizational resources, including data, knowledge, employees’ skills, and established processes.

Enholm et al. (2022), for example, identify conditions that enable or inhibit AI adoption, use, and the organizational effects through which value emerges, suggesting that implementing an AI application and realizing its benefits are related but distinct stages. A system may perform well in technical evaluations yet generate limited operational value if its information is unreliable, its outputs do not fit the decisions required in a workflow, or employees do not incorporate it into their work. Conversely, an application with a more restricted scope may be useful when its capabilities are aligned with a well-defined task and supported by appropriate organizational resources.

Additionally, Sánchez (2025) argues that value creation of GenAI depends on the alignment of social and technical elements, including people, processes, organizational goals, and technological infrastructure. That is, implementing a capable system is only one part of incorporating GenAI into organizational work given that technology must also be integrated into the activities and decisions through which an organization seeks to produce value.

In the customer service context, Grewal et al. (2025) discuss how GenAI can reshape customer communication and service delivery, explaining that the operational consequences of these applications depend both on what the technology can generate and on where it is introduced in the customer journey. Against this backdrop, Raisch and Krakowski (2021) explore the relationship between automation and augmentation, arguing that delegating tasks to machines and supporting human work are interdependent organizational choices rather than mutually exclusive strategies. Thus, organizations may automate some activities while using AI to support human judgment and action in others depending on the stage of the customer journey it’s implemented.

In customer service, both configurations can exist within the same operation; a customer-facing chatbot may address requests through a self-service channel, while an AI copilot may provide information or recommendations to an employee during an assisted interaction. Although both applications can rely on GenAI, they occupy different positions in the service process. The chatbot interacts directly with the customer through an automated system, whereas the copilot supports an employee who remains responsible for the service encounter through the augmentation of human capabilities and skills. Zhang and Narayandas (2026), for example, show that customers’ earlier experiences with a chatbot can influence their responses to subsequent AI-assisted service. At the same time, GenAI-enabled service may involve tensions across dimensions of the customer experience, suggesting that improvements in one outcome should not automatically be assumed to extend to others (Ferraro et al., 2024). Building on this perspective, the following sections develop hypotheses for the operational outcomes associated with each configuration.

\subsection{Automation and chatbot containment}

Customer-service chatbots enable customers to seek information, complete service activities and solve issues by themselves without immediately requesting assistance from a human employee. Compared with chatbots that rely primarily on predefined options, GenAI-enabled chatbots may offer greater flexibility in interpreting natural-language requests and generating human-like responses (Ferraro et al., 2024), emerging field evidence is consistent with this possibility.

In a comparison of an LLM-based chatbot and an existing flow-driven chatbot, Song et al. (2026) reported lower escalation to human agents under the LLM-based configuration. Although the results relate to a specific organizational setting and chatbot design, they suggest that GenAI-enabled interactions may affect the extent to which requests remain within self-service when the chatbot can provide accurate, contextually appropriate responses to complex or multi-intent queries.

In this study, chatbot containment is the percentage of chatbot interactions that end without escalation to a human agent. Each interaction is counted separately, even when the same customer contacts the chatbot more than once. If GenAI enables the chatbot to handle a broader range of requests, a larger share of interactions may end without escalation.

We examine this expectation by comparing mean daily containment during the baseline and GenAI periods across balanced comparison windows.

\textit{H1. Mean daily chatbot containment is higher during the GenAI period than during the baseline period across the balanced comparison windows.}

A difference between period means, however, does not reveal whether containment changed immediately around the rollout or whether its trajectory changed over time. To complement the test of H1, we examine these two temporal patterns using interrupted time-series analysis aiming at assessing whether the level of daily containment changed at rollout and whether the subsequent trend differed from the pre-rollout trend, without specifying a direction for either change.

First, the rollout may coincide with an immediate change in daily containment if the new configuration alters how customer requests are handled from the point of introduction. The size and direction of this change may depend on factors such as the requests the chatbot can address and how customers interact with the revised service. We therefore examine whether containment changed at rollout relative to the level projected from the pre-rollout trajectory, without specifying a direction for that change.

\textit{H2}\textit{a}\textit{. The GenAI rollout is associated with an immediate change in the level of daily chatbot containment.}

Second, the daily containment trajectory may change after rollout so that a variation in trend could reflect a gradual increase or decrease in containment relative to the pre-rollout trend. Potential explanations include changes in customers’ use of the channel, organizational adjustments, or changes to the service over time.

\textit{H}\textit{2b}\textit{. The GenAI rollout is associated with a change in the daily trend of chatbot containment after rollout.}

\subsection{Augmentation, issue resolution, and customer recontact}

Whereas an automated chatbot interacts directly with the customer, a GenAI copilot supports an employee during assisted service. The employee remains responsible for understanding the request, selecting an appropriate response, and conducting the interaction while the GenAI copilot may contribute by helping the employee retrieve information, navigate procedures, or formulate a response.

From an augmentation perspective, service performance depends on the combination of employees’ knowledge and judgment with the information and recommendations made available by the system (Raisch \& Krakowski, 2021). An AI copilot may be useful when employees must navigate a large knowledge base, follow changing procedures, or respond to requests that require information from several sources. By making relevant knowledge easier to access, the system may help employees provide more complete guidance and address customer requests more effectively.

More effective handling may, in turn, reduce the need for customers to contact the company again. Orellana et al. (2024), for example, found that customer-reported issue resolution was associated with lower recontact within 24 hours. Building on this perspective, our study uses recontact as a proxy for issue resolution: if copilot support helps employees address requests more completely, customers may be less likely to require additional assistance.

Although Ni et al. (2026) did not find a statistically significant overall effect of GenAI assistance on customer retrials, a negative relationship between copilot use and recontact remains theoretically plausible. The extent to which this relationship is observed may depend on how the technology is embedded in the service workflow and how recontact is measured. We therefore examine recorded copilot use in relation to recontact across three intervals and propose:

\textit{H3}\textit{a. Operators’ recorded use of the AI copilot is negatively associated with customer recontact within }\textit{24 hours}\textit{.}

\textit{H3}\textit{b. Operators’ recorded use of the AI copilot is negatively associated with customer recontact within 7 days.}

\textit{H3}\textit{c. Operators’ recorded use of the AI copilot is negatively associated with customer recontact within }\textit{30 days}\textit{.}

An AI copilot may contribute to customer satisfaction by helping employees access relevant information and provide clearer and more relevant responses during assisted service. When employees can address customer requests with appropriate guidance, customers may evaluate the interaction more positively.

Field evidence supports the possibility that AI assistance can improve customer evaluations as Zhang and Narayandas (2026) found, in a randomized field experiment, that AI-generated suggestions improved customer sentiment in some service interactions. Their findings suggest that AI assistance can contribute to the customer experience, although the results varied according to the context of the interaction.

Building on this evidence, we expect that copilot support may help employees provide information and guidance that customers perceive as useful. Using the customer satisfaction score (CSAT) as a measure of customer satisfaction, we therefore expect recorded copilot use to be positively associated with customers’ evaluations of service:

\textit{H4}\textit{. Operators’ recorded use of the AI copilot is positively associated with customer satisfaction, as measured by CSAT.}

Another dimension of assisted-service performance is average handling time (AHT), which captures the average time required to conduct and complete service interactions. Employees may spend part of that time searching for information, reviewing procedures, deciding on the next action, and communicating a response to the customer.

An AI copilot may reduce the effort required for some of these activities. By making relevant information and guidance available during an interaction, the system may help employees find answers and proceed through the service process more quickly. While Brynjolfsson et al. (2025) found that the introduction of GenAI assistance improved customer-support productivity, including a reduction in handling time, Ni et al. (2026) found improvements in service speed in a field experiment involving GenAI assistance for customer-service agents.

Building on this evidence, we expect that access to relevant information and guidance may help employees complete service interactions more efficiently. Accordingly, we propose:

\textit{H5}\textit{. Operators’ recorded use of the AI copilot is negatively associated with average handling time.}

\section{Research Design}

We studied two uses of generative AI (GenAI) in routine service operations at Sem Parar. Study 1 asks whether the share of chatbot interactions ending without human escalation changed after the rollout of a GenAI application. Study 2 asks whether the same operator’s monthly performance differed between months with and without recorded Copilot use. The units of analysis are a calendar day and an operator-month, respectively. Neither study involved random assignment.

\subsection{Study 1: Automation with a GenAI Chatbot and Chatbot Containment}

For Study 1, H1 is evaluated across five overlapping balanced comparison windows using two-sided Welch tests, with Holm adjustment across the five comparisons. H2a and H2b are evaluated across three interrupted time-series windows, with Holm adjustment across the six level and trend coefficients.

\subsection{Outcome and data preparation}

The outcome was daily chatbot containment, defined as the percentage of chatbot interactions that ended without escalation to a human agent.

\({Chatbot\,containment}_{t}=\frac{Interactions\,with\,the\,chatbot\,ending\,without\,human\,escalation\,on\,day\,t}{Interactions\,with\,the\,chatbot\,on\,day\,t}\times 100\)

The source dataset contained one observation per date, including the daily chatbot-containment rate and an indicator identifying the baseline and GenAI periods. Containment values were recorded as fractions and multiplied by 100 for analysis. We checked for valid and unique dates, verified that nonmissing containment values ranged from 0 to 1, and confirmed that the phase indicator showed a single transition from baseline to GenAI. The first date labeled as GenAI-enabled was used as the rollout date. Each observed day received equal weight. Accordingly, period means represent the average of daily chatbot-containment percentages rather than a pooled containment rate across all interactions in the period.

\subsection{Descriptive and window-based comparisons}

We examined five balanced comparison windows, each covering equal periods before and after the GenAI rollout: 7 days, 14 days, one calendar month, 45 days, and 90 days. Each baseline period immediately preceded the rollout, while each GenAI period began on the rollout date. These windows allowed us to compare containment over different lengths of time. For each window, the difference in means was calculated as the GenAI-period mean minus the baseline-period mean and reported in percentage points.

\(\Delta {\bar{Y}}_{k}={\bar{Y}}_{GenAI,k}-{\bar{Y}}_{Baseline,k}\)

H1 was evaluated using a two-sided Welch t-test, which allows the variances of the two periods to differ (Welch, 1947). We calculated a 95\% confidence interval for each mean difference and adjusted the five available p-values using the Holm procedure to account for multiple comparisons (Holm, 1979). The Welch comparisons treat daily observations as independent and do not adjust for possible autocorrelation between consecutive days. They should therefore be interpreted as comparisons of period means, with the interrupted time-series models providing a complementary analysis of the temporal pattern.

\subsection{Interrupted time-series analysis}

To examine whether the rollout was associated with a change in the level or trajectory of daily containment, we estimated segmented interrupted time-series models for three windows: one calendar month before and after rollout, 45 days before and after rollout, and 90 days before and after rollout.

The models were estimated only when the selected window contained consecutive daily observations with valid containment values and at least 14 days in each period. Each model included a linear time trend, an indicator for the GenAI period, a post-rollout time term, and weekday fixed effects.

The model was specified as:

\({Y}_{t}={\beta }_{0}+{\beta }_{1}{T}_{t}+{\beta }_{2}{G}_{t}+{\beta }_{3}{P}_{t}+{\gamma }^{T}{W}_{t}+{\varepsilon }_{t}\)

where \({Y}_{t}\) is daily chatbot containment in percentage points on day t;

\({T}_{t}\) is the number of days relative to the rollout date, with rollout coded as zero;

\({G}_{t}\) is an indicator equal to 1 during the GenAI period and 0 during the baseline period;

\({P}_{t}\)  is zero before and on the rollout date and increases by one for each subsequent day;

The term \({\gamma }^{T}{W}_{t}\) represents the combined contribution of the weekday indicators and their corresponding coefficients;

The \(\beta \) coefficients represent the baseline level and trends in chatbot containment and their changes around the rollout: \({\beta }_{0}\) is the projected baseline level on the rollout date for the reference weekday; \({\beta }_{1}\)is the pre-rollout daily trend; \({\beta }_{2}\)is the immediate level change at rollout; and

\({\beta }_{3}\) is the change in the daily trend after rollout;

The term εₜ represents the error term.

We estimated the interrupted time-series models using ordinary least squares (OLS) and calculated heteroskedasticity- and autocorrelation-consistent (HAC) standard errors with a maximum lag of seven days and a small-sample correction, following the Newey–West approach (Newey \& West, 1987). We used t-based inference to calculate confidence intervals and p-values. We also applied the Holm procedure to the six p-values for the level and trend coefficients across the three windows. The reported 95\% confidence intervals were not adjusted for multiple comparisons.

The models assess whether the level and trend of daily containment changed around the rollout, while accounting for weekday differences. The HAC standard errors allow for heteroskedasticity and autocorrelation up to the specified lag. Because the study had no control group, other changes occurring around the same time may have contributed to the observed patterns. The estimates should therefore be interpreted as changes temporally associated with the rollout rather than as established causal effects of GenAI (Bernal et al., 2017).

\subsection{Study 2: Augmentation with an AI Copilot in Assisted Service}

Study 2 examined the association between operators’ recorded use of an AI copilot and customer-service outcomes. The operator-month panel covered 12 consecutive months and included operators from two external service providers. Because operators were not randomly assigned to use the copilot, the analysis estimates associations between recorded use and service outcomes rather than establishing causal effects.

\subsection{Data, measures and estimation sample}

We linked monthly operational records with copilot usage events aggregated by operator and month. The initial panel comprised 5,611 operator-month observations for 1,219 operators. The operator-month was the unit of analysis because the available operational performance indicators were recorded at that level. The main exposure, recorded copilot use, was coded as 1 if at least one copilot event was logged for an operator during the month and 0 otherwise. Operator-months without a matched usage log were classified as having no recorded use. This indicator served as a proxy for monthly copilot use: it identified whether at least one event was recorded during the period, without measuring the duration or intensity of use or establishing whether the copilot was used during a particular customer interaction.

The operational database provided all five indicators for each operator-month when available. These included customer recontact rates within 24 hours, 7 days, and 30 days, customer satisfaction (CSAT), and average handling time (AHT). We used the precomputed recontact rates without reconstructing them from individual call records. A subsequent call counted as a recontact only if it occurred within the specified interval after the initial call and matched both the customer ID and the reason for the initial call. Recontact and CSAT rates were multiplied by 100 and analyzed on a percentage-point scale, while AHT was analyzed in seconds.

Model 2 included the number of cases handled during the operator-month, divided by 100, and two binary indicators of prior performance derived from the operational records. These indicators identified whether the operator was in the highest-performing quartile (Q1) for 24-hour recontact and AHT, respectively, in the immediately preceding calendar month. Each indicator was coded as 1 for Q1 and 0 otherwise. The zero category therefore included observations in Q2, Q3, or Q4, as well as observations for which the prior-month quartile was unavailable. Prior-month information could be unavailable when an operator did not have a record for the immediately preceding month or when the corresponding source quartile was missing.

For each outcome, we constructed a common estimation sample for Models 1 and 2, retaining operator-months with a valid outcome, the required exposure and identifiers, and a valid number of cases handled greater than zero. Estimation samples differed across outcomes because some outcome values were missing or nonfinite: 770 observations were excluded from both the 24-hour recontact and AHT models, 816 from the 7-day recontact models, 853 from the 30-day recontact models, and 1,744 from the CSAT models, resulting in final samples of 4,841, 4,795, 4,758, and 3,867 operator-months, respectively. No additional observations were excluded because of missing exposure or identifiers, missing or nonfinite case volume, or zero or negative case volume.

\subsection{Model specifications}

We estimated two linear fixed-effects specifications for each outcome. Model 1 included the recorded copilot-use indicator, operator fixed effects, and provider-by-month fixed effects. Model 2 added case volume and the two prior-performance indicators to examine whether the association between recorded copilot use and each outcome persisted after accounting for these operational characteristics. Both models used the same outcome-specific sample, allowing their estimates to be compared without changes in sample composition.

\({Y}_{ict}={\beta }_{1}{Use}_{ict}+{\alpha }_{i}+{\lambda }_{ct}+{\varepsilon }_{ict}\)

\({Y}_{ict}={\beta }_{2}{Use}_{ict}+\theta {Cases}_{ict}+{\gamma }_{1}{Q1Recontact}_{i,t-1}+{\gamma }_{2}{Q1AHT}_{i,t-1}+{\alpha }_{i}+{\lambda }_{ct}+{\varepsilon }_{ict}\)

where \({Y}_{ict}\)is the outcome for operator \textit{i}, provider \textit{c}, and month \textit{t}; \({Use}_{ict}\) indicates whether copilot use was recorded; and the terms \({\alpha }_{i}\) and \({\lambda }_{ct}\) represent operator and provider-by-month fixed effects, respectively. \({\beta }_{1}\)and \({\beta }_{2}\) are the estimated associations between recorded copilot use and the outcome in Models 1 and 2, respectively. \({\varepsilon }_{ict}\) is the error term. In Model 2, \({Cases}_{ict}\)is the number of cases handled, scaled per 100 cases. and \(\theta \) is its associated coefficient. The terms \({Q1Recontact}_{i,t-1}\) and \({Q1AHT}_{i,t-1}\) indicate whether the operator was in the highest-performing quartile for 24-hour recontact and AHT, respectively, in the preceding calendar month; \({\gamma }_{1}\) and \({\gamma }_{2}\)are their associated coefficients.

Operator fixed effects account for operator characteristics that remain constant over the observed period, while provider-by-month fixed effects account for factors shared by operators at the same provider in a given month. The copilot-use coefficients are identified from variation in recorded use within operators over their observed months, after accounting for provider-by-month effects and, in Model 2, the included covariates (Wooldridge, 2010). Because case volume was measured during the same month as copilot use and the outcomes, Model 2 is interpreted as estimating an adjusted association. The fixed effects were absorbed iteratively before estimating the regression coefficients by ordinary least squares, following an approach for linear models with multiple high-dimensional fixed effects (Guimarães \& Portugal, 2010).

For each outcome and specification, we clustered standard errors by operator to allow for dependence across monthly observations for the same operator. We calculated conventional two-sided p-values and 95\% confidence intervals using a t distribution with degrees of freedom equal to the number of operator clusters minus one. For the copilot-use coefficient in Model 2, we used two-sided wild cluster bootstrap p-values as the primary basis for assessing statistical significance. We preferred this procedure because it estimates the reference distribution of the test statistic while preserving dependence within operators and holding the observed regressors fixed (Cameron \& Miller, 2015). We used 10,000 replications and a fixed random seed. In each replication, all observations for a given operator received the same Rademacher weight. We used conventional cluster-robust p-values for the Model 2 controls and all Model 1 coefficients.

We report within R2 for each model, calculated after absorbing the operator and provider-by-month fixed effects. Because H3a–H5 specify directional research expectations while the conventional tests are two-sided, a statistically significant coefficient supports a hypothesis only when its estimated sign is consistent with the proposed direction. No multiple-testing adjustment was applied across the five outcomes.

\section{Results}

\subsection{Study 1: Automation with a GenAI Chatbot and Chatbot Containment}

All five comparison windows contained complete daily observations in both the baseline and GenAI periods. The longest window covered 90 days immediately preceding the rollout and 90 days beginning on the rollout date, totaling 180 consecutive days.

Mean daily chatbot containment was higher during the GenAI period in all five comparison windows (Table 1). Across the windows, baseline means ranged from 68.87\% to 69.74\%, whereas GenAI-period means ranged from 72.23\% to 74.63\%. The estimated difference was largest in the one-week window, at 5.39 percentage points, and was 2.49 percentage points in the window covering 90 days per period. All five Welch comparisons (1947) were statistically significant after Holm (1979) adjustment (all adjusted p < .001), providing support for H1.

\noindent\textbf{Table 1. Mean daily chatbot containment and Welch comparisons by window}

\begin{center}\scriptsize\resizebox{\linewidth}{!}{%

\begin{tabular}{p{3cm}p{2.4cm}p{2.4cm}p{2.4cm}p{2.4cm}p{2.4cm}}

\toprule

\textbf{Comparison } \textbf{window} & \textbf{Days per period} & \textbf{Baseline mean (SD) } \textbf{[95\% CI]} & \textbf{GenAI mean (SD)} \textbf{ [95\% CI]} & \textbf{Difference, pp [95\% CI]} & \textbf{Holm-adjusted }\textbf{p} \\

\midrule

One week & 7 & 69.25 (0.85) [68.46, 70.04] & 74.63 (0.87) [73.83, 75.43] & 5.39 [4.39, 6.39] & 1.25 × 10\textsuperscript{−7} \\

Two weeks & 14 & 68.87 (0.84) [68.38, 69.36] & 74.21 (1.09) [73.58, 74.83] & 5.33 [4.58, 6.09] & 8.11 × 10\textsuperscript{−13} \\

One calendar month & 31 & 68.95 (1.19) [68.51, 69.39] & 73.18 (2.09) [72.41, 73.95] & 4.23 [3.36, 5.10] & 2.22 × 10\textsuperscript{−12} \\

45 days per period & 45 & 69.71 (1.62) [69.22, 70.19] & 72.32 (2.27) [71.64, 73.00] & 2.61 [1.79, 3.44] & 4.59 × 10\textsuperscript{−8} \\

90 days per period & 90 & 69.74 (3.80) [68.95, 70.54] & 72.23 (2.73) [71.66, 72.81] & 2.49 [1.52, 3.46] & 1.17 × 10\textsuperscript{−6} \\

\bottomrule

\end{tabular}}\end{center}

Note. Differences are GenAI-period means minus baseline-period means, expressed in percentage points (pp). Confidence intervals (CIs) are 95\% intervals and were not adjusted for multiple comparisons. Welch-test p-values were adjusted across the five window comparisons using the Holm procedure. Values are rounded independently.

The interrupted time-series models examined whether daily containment changed in level at rollout and whether its subsequent trend differed from the pre-rollout trend (Table 2). Consistent with H2a, the estimated immediate level change was positive in the one-month window (+7.11 percentage points) and the 45-day-per-period window (+7.34 percentage points), with both estimates remaining statistically significant after Holm adjustment. In the 90-day-per-period window, however, the estimated immediate level change was not statistically significant. Thus, H2a received support in two of the three windows.

For H2b, the estimated change in the daily trend was negative and statistically significant in the one-month window (−0.131 percentage points per day; adjusted p = .007), but not in the two longer windows. H2b therefore received support in one of the three windows. The negative coefficient indicates that the post-rollout slope was lower than the pre-rollout slope, even though it does not, by itself, establish that containment declined after rollout.

\noindent\textbf{Table 2. Interrupted time-series estimates with HAC standard errors}

\begin{center}\scriptsize\resizebox{\linewidth}{!}{%

\begin{tabular}{p{3cm}p{1.8cm}p{1.8cm}p{1.8cm}p{1.8cm}p{1.8cm}p{1.8cm}}

\toprule

\textbf{Window} & \textbf{Days} & \textbf{Estimated term} & \textbf{Estimate} & \textbf{95\% CI, unadjusted} & \textbf{Raw } \textbf{p}\textbf{-value} & \textbf{Holm-adjusted }\textbf{p} \\

\midrule

One calendar month & 62 & Immediate level change (pp) & 7.11 & [5.66, 8.56] & < .001 & < .001 \\

One calendar month & 62 & Change in daily trend (pp/day) & −0.131 & [−0.211, −0.052] & .002 & .007 \\

45 days per period & 90 & Immediate level change (pp) & 7.34 & [5.79, 8.90] & < .001 & < .001 \\

45 days per period & 90 & Change in daily trend (pp/day) & −0.044 & [−0.103, 0.014] & .134 & .403 \\

90 days per period & 180 & Immediate level change (pp) & 2.15 & [−1.34, 5.63] & .225 & .451 \\

90 days per period & 180 & Change in daily trend (pp/day) & −0.034 & [−0.122, 0.055] & .455 & .455 \\

\bottomrule

\end{tabular}}\end{center}

Note. Models included weekday fixed effects and heteroskedasticity- and autocorrelation-consistent (HAC) standard errors with a maximum lag of seven days. Holm adjustment was applied across the six tests in the interrupted time-series analysis. Confidence intervals are 95\% intervals and were not adjusted for multiple comparisons. The immediate level change is the estimated change at rollout relative to the projected pre-rollout level. The change in daily trend is the difference between the post-rollout and pre-rollout slopes.

Overall, the results support H1, as mean daily chatbot containment was higher during the GenAI period across all five comparison windows. H2a received support in two of the three interrupted time-series windows, which showed a significant immediate increase in containment, while H2b received support in one window, where the post-rollout trend differed significantly from the pre-rollout trend. Together, these findings suggest a possible association between the GenAI rollout and chatbot containment, although the temporal pattern varied across observation windows.

\subsection{Study 2: Augmentation with an AI Copilot in Assisted Service}

The outcome-specific estimation samples ranged from 3,867 operator-months and 801 operators for customer satisfaction (CSAT) to 4,841 operator-months and 950 operators for 24-hour recontact and average handling time (AHT). For each outcome, Models 1 and 2 used the same estimation sample. Table 3 presents the estimated associations between recorded copilot use and the five service outcomes, together with the Model 2 control coefficients.

\noindent\textbf{Table 3. Associations between recorded AI copilot use and assisted-service outcomes}

\begin{center}\scriptsize\resizebox{\linewidth}{!}{%

\begin{tabular}{p{3cm}p{2.4cm}p{2.4cm}p{2.4cm}p{2.4cm}p{2.4cm}}

\toprule

\textbf{Variable} & \textbf{24-hour recontact (pp)} & \textbf{7-day recontact (pp)} & \textbf{30-day recontact (pp)} & \textbf{CSAT (pp)} & \textbf{AHT (seconds)} \\

\midrule

Model 1 &  &  &  &  &  \\

Recorded copilot use & −0.663** (0.246) & −0.838** (0.291) & −1.281*** (0.290) & −0.141 (0.585) & −3.568 (8.533) \\

Within R\textsuperscript{2} & .0014 & .0017 & .0038 & .0000 & .0001 \\

\textbf{Model 2} &  &  &  &  &  \\

Recorded copilot use & −0.506* (0.228) & −0.650* (0.272) & −1.030*** (0.274) & −0.254 (0.566) & 7.277 (8.437) \\

Cases handled, per 100 & −0.143** (0.047) & −0.159** (0.058) & −0.230*** (0.058) & 0.061 (0.116) & −11.318*** (1.842) \\

Prior-month recontact: Q1 & −0.093 (0.307) & −0.303 (0.382) & −0.247 (0.368) & 0.393 (0.549) & 2.568 (9.380) \\

Prior-month AHT: Q1 & −0.093 (0.346) & −0.044 (0.417) & −0.084 (0.448) & −1.141 (0.618) & −38.710*** (6.933) \\

Within R\textsuperscript{2} & .0041 & .0045 & .0087 & .0014 & .0261 \\

Operator fixed effects & Yes & Yes & Yes & Yes & Yes \\

Provider-by-month FE & Yes & Yes & Yes & Yes & Yes \\

Operator-months & 4,841 & 4,795 & 4,758 & 3,867 & 4,841 \\

\bottomrule

\end{tabular}}\end{center}

Note. Both models include operator and provider-by-month fixed effects. Model 1 includes recorded copilot use without additional covariates; Model 2 adds cases handled and the two prior-month performance indicators. Each Q1 indicator equals 1 for the highest-performing quartile and 0 otherwise; the zero category includes Q2–Q4 and observations with an unavailable prior-month quartile. Standard errors in parentheses are clustered by operator. Significance for recorded copilot use in Model 1 and for the Model 2 controls is based on conventional operator-clustered p-values. Significance for recorded copilot use in Model 2 is based on wild cluster bootstrap p-values; the standard error shown for that coefficient is the conventional operator-clustered standard error. Tests are two-sided and were not adjusted for multiple comparisons across outcomes. Within R\textsuperscript{2} is calculated after absorbing operator and provider-by-month fixed effects. pp = percentage points. * p < .05, ** p < .01, *** p < .001..

Recorded copilot use was negatively associated with all three recontact outcomes in both specifications. In Model 1, recorded use was associated with 0.66 percentage points lower 24-hour recontact (p = .007), 0.84 percentage points lower 7-day recontact (p = .004), and 1.28 percentage points lower 30-day recontact (p < .001). The associations remained negative and statistically significant in Model 2 even after the inclusion of the control variables.

The associations remained negative and statistically significant in Model 2 after the inclusion of the control variables: recorded copilot use was associated with 0.51 percentage points lower 24-hour recontact (bootstrap p = .026), 0.65 percentage points lower 7-day recontact (bootstrap p = .014), and 1.03 percentage points lower 30-day recontact (bootstrap p < .001). These results are consistent with H3a, H3b, and H3c, respectively.

The results did not support both H4 and H5. For CSAT, the association with recorded copilot use was not statistically significant in either specification; the Model 2 estimate was −0.25 percentage points (bootstrap p = .660). For AHT, the estimate was negative in Model 1 (−3.57 seconds, p = .676) and positive in Model 2 (+7.28 seconds, bootstrap p = .406), but neither association was statistically significant.

Regarding the Model 2 controls, each additional 100 cases handled was associated with 0.14 percentage points lower 24-hour recontact (p = .003), 0.16 percentage points lower 7-day recontact (p = .006), and 0.23 percentage points lower 30-day recontact (p < .001). Case volume was also associated with 11.32 seconds lower AHT (p < .001), whereas its association with CSAT was not statistically significant (p = .599). These control coefficients are based on conventional operator-clustered inference.

The prior-month 24-hour recontact Q1 indicator was not statistically significant in any of the five outcome models. The prior-month AHT Q1 indicator was associated with 38.71 seconds lower AHT (p < .001), while its associations with the three recontact outcomes and CSAT were not statistically significant. For each indicator, Q1 observations were compared with all other observations, including those with unavailable prior-month quartiles.

Overall, the adjusted results support H3a–H3c, indicating negative associations between recorded copilot use and customer recontact across all three intervals, but do not support the hypothesized associations with customer satisfaction or average handling time.

\section{Discussion}

The findings suggest that the operational consequences of GenAI depend on the service workflow in which it is embedded and on the outcomes used to assess performance. Across the two studies, higher containment during the GenAI-enabled chatbot period and lower recontact during months with recorded copilot use were observed alongside statistically nonsignificant associations with customer satisfaction and average handling time. These patterns highlight the importance of examining multiple dimensions of service performance rather than assuming that they will change together or that GenAI will have the same association with every outcome across the customer-service workflow (Brynjolfsson et al., 2025; Ni et al., 2026).

The two deployments also illustrate the distinction between automation and augmentation. Raisch and Krakowski (2021) argue that delegating tasks to technology and supporting human work are interdependent organizational choices rather than mutually exclusive strategies. In the present setting, the GenAI chatbot was designed to address customer requests directly, while the GenAI copilot supported employees who remained responsible for assisted interactions. Examining both configurations within the same service system shows how organizations can apply GenAI to different parts of a workflow. The studies examine these configurations separately, however, and do not test how a customer’s experience in self-service influences a subsequent assisted interaction due to data availability.

For the automation configuration, the higher mean containment observed during the GenAI period is consistent with evidence that LLM-based chatbots can reduce escalation to human agents compared with flow-driven alternatives (Song et al., 2026). Several mechanisms may help explain this pattern. The LLM-based interface could interpret requests expressed in different ways and maintain conversational context, while retrieval-augmented generation (RAG) enabled the system to draw on an external knowledge base when generating responses. Together, these capabilities may have helped the chatbot address a wider range of customer requests and produce responses tailored to the interaction, potentially reducing the need for human escalation.

In the augmentation configuration, the negative associations between recorded copilot use and recontact are consistent with the possibility that customers required less subsequent assistance. Since recontact may indicate that an initial issue was not satisfactorily resolved, the findings may reflect more effective handling of some customer requests (Orellana et al., 2024). One possible explanation concerns how operators accessed information during service interactions. Before the copilot, operators could rely on their training and memory, consult extensive FAQ documents, or seek guidance from colleagues and supervisors. The copilot may have made relevant information easier and faster to retrieve, helping operators provide more complete and consistent responses and reducing the likelihood of errors or omissions that could prompt customers to contact the service again.

However, the recontact findings differ from the overall result reported by Ni et al. (2026), who found no statistically significant effect of GenAI assistance on customer retrials. Ni et al. examined whether customers returned with the same issue within three days. We measured repeat calls from the same customer for the same reason within 24 hours, 7 days, and 30 days. Differences in service workflows, copilot capabilities, observation intervals, and research designs may also contribute to the distinct findings, although the present analysis cannot determine their relative importance.

The associations with customer satisfaction and average handling time were not statistically significant, so the recontact findings should not be interpreted as evidence of either more favorable customer evaluations or faster interactions. This distinction is consistent with Brynjolfsson et al. (2025), who found improvements in agent productivity without an economically significant average change in their surveyed customer-satisfaction measure. At the same time, the AHT finding differs from studies reporting faster service following the introduction of AI assistance (Brynjolfsson et al., 2025; Ni et al., 2026). Together, these comparisons reinforce the importance of treating operational efficiency, subsequent customer contact, and customer evaluations as related but distinct dimensions of service performance.

The case-volume results provide additional context. In the adjusted models, handling more cases was associated with lower recontact rates across all three intervals and lower average handling time, while its association with customer satisfaction was not statistically significant. Research on outsourced contact centers similarly emphasizes the importance of considering both efficiency and effectiveness rather than relying on speed or throughput alone (Tate \& van der Valk, 2008). Because case volume and service outcomes were measured in the same month, the analysis cannot establish the direction of their relationship: shorter interactions may have enabled operators to handle more cases, while case complexity, scheduling, and work allocation may also have influenced both volume and performance.

Finally, our findings highlight the importance of workflow design in assessing the business value of GenAI. As Enholm et al. (2022) argue, AI systems can create value when their capabilities are aligned with specific tasks and supported by complementary organizational resources and processes. In customer service, this means considering not only what a system can do, but also what information it can access and how it fits into the work of chatbots and human operators.

\section{Conclusion}

Our study examined the association between GenAI deployment and use and customer-service performance across automation and augmentation workflows. By bringing a customer-facing chatbot and an employee-facing copilot into a common organizational setting, it considered how the same general-purpose technology can occupy different positions in a service system and be evaluated through different operational outcomes.

Our findings indicate that average chatbot containment was higher during the GenAI-enabled period, while recorded copilot use was associated with lower recontact across three intervals. The associations with customer satisfaction and average handling time were not statistically significant. These observational results do not establish causal effects, but they show why the assessment of GenAI should extend beyond a single indicator.

The paper’s contribution is to connect where GenAI is deployed, how work is organized, and what is measured. From this perspective, business value is not a property of the model alone; it is assessed through the service activities the system supports and the outcomes an organization seeks to improve.

For managers, these findings suggest that the assessment of a GenAI deployment should begin with the task the system is expected to support and extend to the outcomes relevant to that task. Containment can help monitor self-service, while recontact, handling time, and customer satisfaction provide additional perspectives on assisted service. Considering these indicators together can reveal patterns that would be less visible if performance were assessed through a single measure.

For researchers, the findings point to the value of examining GenAI across different service tasks and performance measures. Future studies could use experimental or quasi-experimental designs to assess causal effects and investigate how factors such as information retrieval, response quality, and operator behavior contribute to the observed outcomes. Further research could also examine whether these patterns persist across organizations, customer-service channels, and longer periods.

\subsection{Limitations and future research}

We acknowledge the existing of limitations that should be considered when interpreting the findings.

First, Study 1 compared containment before and after the GenAI rollout without a control group, and its overlapping comparison windows are not independent replications. In Study 2, operator and provider-by-month fixed effects accounted for some sources of variation, but time-varying factors such as case complexity, work assignments, and operators’ decisions to use the copilot may still have influenced the results. The findings should therefore be interpreted as associations rather than causal effects.

Second, neither containment nor the absence of a repeat call from the same customer for the same reason establishes that the issue was resolved. The daily and operator-month aggregates prevented us from accounting for individual case complexity or determining whether an operator used the copilot during a particular interaction. The monthly use indicator captured whether at least one event was recorded. It provided no information about the frequency, duration, or quality of use, and incomplete logging or matching may have caused us to miss some instances of use.

Third, Study 2 samples varied across outcomes because observations with missing outcomes were excluded, although both models used the same sample for each outcome. For the prior-performance controls, observations without an available quartile were grouped with those outside Q1, which may affect interpretation of the Q1 coefficients. The five outcome tests were not adjusted for multiple comparisons. Finally, the study examined one organization and two external service providers, which may limit the applicability of the findings to other settings.

Future research could use randomized or controlled designs to strengthen causal inference and examine deployments across multiple organizations and service contexts. Linking chatbot and assisted-service records to customers’ own assessments of issue resolution could help establish how well containment and recontact reflect actual resolution. Further studies could examine how case complexity, employee experience, workflow design, and different forms or levels of copilot use relate to service outcomes. Finally, longer observation periods could help establish whether the observed patterns persist as employees, customers, and organizations adapt to GenAI-enabled workflows.

\section*{References}

\noindent Brynjolfsson, E., Li, D., \& Raymond, L. (2025). Generative AI at work. The Quarterly Journal of Economics, 140(2), 889–942. \url{https://doi.org/10.1093/qje/qjae044}\par

\noindent Cameron, A. C., \& Miller, D. L. (2015). A practitioner’s guide to cluster-robust inference. Journal of Human Resources, 50(2), 317–372. \url{https://doi.org/10.3368/jhr.50.2.317}\par

\noindent Challapally, A., Pease, C., Raskar, R., \& Chari, P. (2025). The GenAI divide: State of AI in business 2025. MIT Project NANDA. \url{https://mlq.ai/media/quarterly_decks/v0.1_State_of_AI_in_Business_2025_Report.pdf}\par

\noindent Enholm, I. M., Papagiannidis, E., Mikalef, P., \& Krogstie, J. (2021). Artificial intelligence and business value: A literature review. Information Systems Frontiers, 24, 1709–1734. \url{https://doi.org/10.1007/s10796-021-10186-w}\par

\noindent Ferraro, C., Demsar, V., Sands, S., Restrepo, M., \& Campbell, C. (2024). The paradoxes of generative AI-enabled customer service: A guide for managers. Business Horizons, 67(5), 549–559. \url{https://doi.org/10.1016/j.bushor.2024.04.013}\par

\noindent Grewal, D., Satornino, C. B., Davenport, T., \& Guha, A. (2025). How generative AI is shaping the future of marketing. Journal of the Academy of Marketing Science, 53(3), 702–722. \url{https://doi.org/10.1007/s11747-024-01064-3}\par

\noindent Guimarães, P., \& Portugal, P. (2010). A simple feasible procedure to fit models with high-dimensional fixed effects. The Stata Journal, 10(4), 628–649. \url{https://doi.org/10.1177/1536867X1101000406}\par

\noindent Holm, S. (1979). A simple sequentially rejective multiple test procedure. Scandinavian Journal of Statistics, 6(2), 65–70. \url{https://www.jstor.org/stable/4615733}\par

\noindent Bernal, J. L., Cummins, S., \& Gasparrini, A. (2017). Interrupted time series regression for the evaluation of public health interventions: A tutorial. International Journal of Epidemiology, 46(1), 348–355. \url{https://doi.org/10.1093/ije/dyw098}\par

\noindent Newey, W. K., \& West, K. D. (1987). A simple, positive semi-definite, heteroskedasticity and autocorrelation consistent covariance matrix. Econometrica, 55(3), 703–708. \url{https://doi.org/10.2307/1913610}\par

\noindent Ni, X., Wang, Y., Feng, T., Lu, L. X., Wang, Y., \& Zhou, C. (2026). Generative AI in action: Field experimental evidence from Alibaba’s customer service operations. arXiv. \url{https://arxiv.org/abs/2603.29888}\par

\noindent Oliveira, A. F., \& Joia, L. A. (2011). Call center operational performance indicators and customer satisfaction: An explanatory-exploratory investigation. International Journal of Information Systems in the Service Sector, 3(2). \url{https://doi.org/10.4018/jisss.2011040102}\par

\noindent Orellana, S., Magga, L., Gorgi, P., Kweon, H., \& Bahamonde, F. (2024). Estimating causal effects of customer satisfaction on downstream metrics in a multi-queue contact center. arXiv. \url{https://arxiv.org/abs/2412.04860}\par

\noindent Raisch, S., \& Krakowski, S. (2021). Artificial intelligence and management: The automation–augmentation paradox. Academy of Management Review, 46(1). \url{https://doi.org/10.5465/amr.2018.0072}\par

\noindent Sánchez, M. A. (2025). Exploring value creation of generative artificial intelligence in organizations: A systematic review. Strategic Business Research, 1(1), Article 100015. \url{https://doi.org/10.1016/j.sbr.2025.100015}\par

\noindent Song, B., Gaur, V., \& Zhu, R. (2026). Can LLM chatbots replace flow-driven chatbots in customer service? [Working paper]. SSRN. \url{https://doi.org/10.2139/ssrn.5223645}\par

\noindent Tate, W. L., \& van der Valk, W. (2008). Managing the performance of outsourced customer contact centers. Journal of Purchasing and Supply Management, 14(3), 160–169. \url{https://doi.org/10.1016/j.pursup.2008.04.002}\par

\noindent Welch, B. L. (1947). The generalization of “Student’s” problem when several different population variances are involved. Biometrika, 34(1–2), 28–35. \url{https://doi.org/10.1093/biomet/34.1-2.28}\par

\noindent Westenberger, J., Schuler, K., \& Schlegel, D. (2022). Failure of AI projects: Understanding the critical factors. Procedia Computer Science, 196, 69–76. \url{https://doi.org/10.1016/j.procs.2021.11.074}\par

\noindent Wooldridge, J. M. (2010). Econometric analysis of cross section and panel data (2nd ed.). MIT Press.\par

\noindent Zhang, S., \& Narayandas, D. (2026). Engaging customers with AI in online chats: Evidence from a randomized field experiment. Management Science, 72(1), 73–95. \url{https://doi.org/10.1287/mnsc.2022.03920}\par

\end{document}